\documentclass[lettersize,journal]{IEEEtran}
\usepackage{amsmath,amsfonts}
\usepackage{algorithmic}
\usepackage{algorithm}
\usepackage{array}
\usepackage[caption=false,font=normalsize,labelfont=sf,textfont=sf]{subfig}
\usepackage{textcomp}
\usepackage{stfloats}
\usepackage{url}
\usepackage{verbatim}
\usepackage{graphicx}
\usepackage{cite}
\usepackage{listings}%
\usepackage{amsmath,amssymb,amsfonts}
\usepackage{graphicx}
\usepackage{textcomp}
\usepackage{graphicx}
\usepackage{caption}
\usepackage{subcaption}
\usepackage{xcolor}
\usepackage{booktabs}
\usepackage{array}
\usepackage{multirow}
\usepackage{hyperref}
\usepackage[caption=false]{subfig}
\usepackage{lipsum}
\usepackage{orcidlink}
\hypersetup{colorlinks=false}
\begin{document}

\title{Self-Attentive Channel-Token Precoding for Multiuser Massive MIMO Downlink}

\author{Tarvir Anjum Aditto\orcidlink{0009-0007-6430-4600},~\IEEEmembership{Graduate Student Member,~IEEE}, Utsab Saha\orcidlink{0000-0003-2106-8648},~\IEEEmembership{Graduate Student Member,~IEEE}, Yue~Rong\orcidlink{0000-0002-5831-7479},~\IEEEmembership{Senior Member,~IEEE}, Md~Rakibul~Hasan\orcidlink{0000-0003-2565-5321},~\IEEEmembership{Graduate Student Member,~IEEE}
\thanks{T. A. Aditto and U. Saha both are with the Department of Computer Science and Engineering, BRAC University, Dhaka 1212, Bangladesh (e-mail: tarvir.anjum@bracu.ac.bd, utsab.saha@bracu.ac.bd).}
\thanks{Y. Rong and M. R. Hasan both are with the School of Electrical Engineering, Computing and Mathematical Sciences, Curtin University, Bentley, WA 6102, Australia (e-mail: y.rong@curtin.edu.au).}
\thanks{M. R. Hasan is also with the School of Electrical Engineering and Computer Science, The University of Queensland, Brisbane, QLD 4072, Australia (e-mail: r.hasan@uq.edu.au).}}



\maketitle

\begin{abstract}
Classical linear precoders can degrade under imperfect channel state information (CSI) and high user loading. This letter proposes BeamTransformer, a channel-token Transformer precoder that represents each user's estimated channel as a token and applies multi-head self-attention to capture cross-user interference. A dedicated signal-to-noise ratio (SNR) token enables adaptation across downlink SNRs. BeamTransformer is first pretrained to imitate weighted minimum mean-square error (WMMSE), then fine-tuned to maximize sum-rate. For a geometry-based channel with $N_t=32$ antennas and $K=8$ users, it achieves $23.56$~bps/Hz at SNR $=20$~dB and pilot SNR $\rho_p=0$~dB, improving on WMMSE by $37\%$. BeamTransformer also exhibits greater robustness to channel-estimation errors, outperforming the considered baselines at low pilot SNRs. These results indicate the potential of attention-based precoding under imperfect CSI. Code will be publicly available at \href{https://github.com/Aditto03/Self-Attentive-Channel-Token-Precoding-for-Multiuser-Massive-MIMO-Downlink}{https://github.com/Aditto03/BeamTransformer}.
\end{abstract}

\begin{IEEEkeywords}
Massive MIMO, beamforming, deep learning, Transformer, sum-rate,
TDD.\end{IEEEkeywords}

\section{Introduction}

\IEEEPARstart{D}{ownlink} beamforming is one of the key tools in massive multiple-input multiple-output (MIMO) systems. It allows base stations equipped with large antenna arrays to serve multiple users simultaneously while suppressing inter-user interference \cite{marzetta2010, rusek2013}. The transmit precoding matrix is designed using channel state information (CSI) at the base station (BS), which captures the combined effect of fading, scattering, and path loss on the wireless channel \cite{precoding, hybrid_beamforming, CnnTransformer}. In practice, CSI is estimated from uplink pilots under a time division duplex (TDD) protocol, but obtaining precise CSI is challenging in practice~\cite{Liang2026}, limiting precoder performance~\cite{tdd_fdd}.

Classical linear precoders, such as maximum-ratio transmission (MRT), zero-forcing (ZF), and regularized ZF (RZF), have closed-form designs, whereas weighted minimum mean-square error (WMMSE) precoding requires iterative optimization~\cite{shi2011wmmse}. MRT does not suppress multiuser interference, while ZF may amplify noise when channels are correlated. RZF balances these effects through scalar regularization~\cite{precoding,spencer2004,peel2005}. However, this may not fully capture heterogeneous interference under imperfect CSI and high user loading.

Deep learning (DL) provides a data-driven alternative to conventional precoding. Xia \emph{et al.}~\cite{xia2020} used neural networks to approximate WMMSE-based sum-rate optimization, while Hu \emph{et al.}~\cite{hu2021} unfolded WMMSE iterations into a trainable architecture. Zhang \emph{et al.}~\cite{zhang2022} proposed a convolutional neural network (CNN)-based precoding framework. More recently, Transformer-based architectures have been explored for multiuser precoding. Duan \emph{et al.}~\cite{duan2026} developed a Graph Transformer that exploits the permutation properties of the precoding policy and uses attention to capture multiuser interference, but does not evaluate precoding under imperfect CSI. Li \emph{et al.}~\cite{li2026} proposed a task-scalable Transformer framework that accommodates different user numbers, antenna configurations, power budgets, and beamforming objectives through direct generalization or fine-tuning. They also consider imperfect CSI as a robustness setting, but use an normalized mean square error (NMSE)-controlled channel error model rather than explicitly modeling pilot-based channel estimation. These studies demonstrate the potential of attention-based architectures for modeling multiuser interactions and improving the scalability of learned precoders. This motivates a Transformer precoder that is trained directly on imperfect CSI over a range of pilot signal-to-noise ratios (SNRs) and adapts to the downlink operating SNR.

Motivated by this gap, we propose BeamTransformer, a channel-token Transformer precoder for massive-MIMO downlink transmission with imperfect CSI. BeamTransformer treats each user's estimated channel as a sequence token and leverages multi-head self-attention to capture inter-user channel dependencies relevant to precoding. This design aligns with the beamforming problem, because the optimal beam for one user depends not only on its own channel but also on the relative channel geometry of other concurrently served users. A dedicated SNR token conditions the precoder on the operating downlink SNR, enabling a single model to operate over a range of SNRs. This design is motivated in part by RZF, whose scalar regularization depends on the SNR, becoming stronger at low SNR to limit noise enhancement and weaker at high SNR to enable more aggressive interference suppression. The network is initialized by MSE-based imitation of a WMMSE precoder and subsequently fine-tuned end-to-end using the achievable sum-rate evaluated on the true channel. Simulations against MRT, ZF, RZF, WMMSE, and representative DL baseline~\cite{zhang2022} show consistent sum-rate gains across data-SNR and CSI-quality settings. 

\section{System Model and Problem Formulation}
\label{sec: II}
Let's consider a single-cell downlink massive MIMO system where a BS equipped with $N_t$ transmit antennas simultaneously serves $K$ single-antenna users. In this system, a fully digital precoding architecture is adopted wherein each antenna is driven by a dedicated RF chain. Let 
$\mathbf{h}_k \in \mathbb{C}^{N_t}$ denote the downlink channel vector of user $k$, and define the channel matrix as
\begin{equation}
    \mathbf{H} = [\mathbf{h}_1,\mathbf{h}_2,\ldots,\mathbf{h}_K]^H \in \mathbb{C}^{K \times N_t}.
\end{equation}
The channel is modelled using a geometry-based stochastic model:
\begin{equation}
  \mathbf{h}_k = \frac{1}{\sqrt{L}} \sum_{\ell=1}^{L}
    \alpha_{k,\ell} \, \mathbf{a}(\theta_{k,\ell}),
  \label{eq:channel}
\end{equation}
where $L$ is the number of multipath components per user,
$\alpha_{k,\ell} \sim \mathcal{CN}(0, 1)$ are complex path gains, and $\mathbf{a}(\theta) \in \mathbb{C}^{N_t}$ is the uniform linear array (ULA) steering vector:

\begin{equation}
  [\mathbf{a}(\theta)]_n = \frac{1}{\sqrt{N_t}}
    e^{j\frac{2\pi d}{\lambda} n \sin(\theta)}, \quad n = 0, \ldots, N_t - 1,
\end{equation}
with $d$ the antenna spacing and $\lambda$ the carrier wavelength. In our study, we set $d = \lambda/2$, for which the phase reduces to
$\pi n \sin(\theta)$. The mean angle of departure (AoD) of each user is randomly distributed over the angular sector covered by the transmitter, and the individual path AoDs are randomly perturbed around this mean according to the angular spread of the propagation environment.


The BS transmits the linearly precoded signal
\begin{equation}
    \mathbf{x} = \mathbf{W}\mathbf{s},
\end{equation}
where $\mathbf{W}=[\mathbf{w}_1,\ldots,\mathbf{w}_K]\in\mathbb{C}^{N_t\times K}$ is the downlink beamforming matrix, $\mathbf{s}\in\mathbb{C}^{K}$ is the transmitted data symbol vector with $\mathbb{E}[\mathbf{s}\mathbf{s}^H]=\mathbf{I}_K$, and $\mathbf{w}_k$ is the beamforming vector intended for user $k$. The received signal at user $k$ is
\begin{equation}
    y_k = \mathbf{h}_k^H\mathbf{w}_k s_k
    + \sum_{j\neq k}\mathbf{h}_k^H\mathbf{w}_j s_j
    + n_k,
    \qquad
    n_k\sim\mathcal{CN}(0,\sigma_n^2),
\end{equation}
where $\sigma_n^2$=$P_{tot}$/$\rho$, and $\rho$ is downlink SNR. The beamformer is constrained by the total BS transmit power $\|\mathbf{W}\|_F^2 \leq P_{\mathrm{tot}}$.

In practice, the BS does not have access to the true channel $\mathbf{H}$, but only to an imperfect channel estimate $\widehat{\mathbf{H}}$. Therefore, the beamformer must be designed using $\widehat{\mathbf{H}}$ rather than the unavailable true channel $\mathbf{H}$.  For user $k$, the estimated channel is modeled as $\widehat{\mathbf{h}}_k = \mathbf{h}_k + \mathbf{e}_k$ and $\mathbf{e}_k \sim \mathcal{CN}(\mathbf{0},\sigma_e^2\mathbf{I}_{N_t})$. Here $\sigma_e^2 = 1/N_t (1 + \rho_p)$ and $\rho_p$ is the pilot SNR.
A time division duplex (TDD) protocol is assumed, so that downlink CSI is obtained from uplink pilot measurements via channel reciprocity, and the resulting estimation quality is governed entirely by the pilot SNR $\rho_p$: a higher $\rho_p$ yields a lower estimation error $\sigma_e^2$. To make the model robust across this range of CSI quality, $\rho_p$ is drawn uniformly from $[0, 20]$~dB per sample during training.

For a given true channel realization $\mathbf{H}$ and beamforming matrix $\mathbf{W}$, the signal-to-interference-plus-noise ratio (SINR) of user $k$ is
\begin{equation}
    \mathrm{SINR}_k(\mathbf{H},\mathbf{W})
    =
    \frac{|\mathbf{h}_k^H\mathbf{w}_k|^2}
    {\sum_{j\neq k}|\mathbf{h}_k^H\mathbf{w}_j|^2+\sigma_n^2}.
\end{equation}
The corresponding achievable downlink sum-rate is
\begin{equation}
    R(\mathbf{H},\mathbf{W})
    =
    \sum_{k=1}^{K}
    \log_2\left(1+\mathrm{SINR}_k(\mathbf{H},\mathbf{W})\right).
\end{equation}

The ideal robust downlink beamforming problem can therefore be formulated as

\begin{equation}
    \mathbf{W}^{\star}(\widehat{\mathbf{H}},\rho)
=
\arg\max_{\mathbf{W}\in\mathbb{C}^{N_t\times K}}
\mathbb{E}_{\mathbf{H}\mid \widehat{\mathbf{H}},\rho}
\left[ R(\mathbf{H},\mathbf{W}) \right].
\end{equation}


This formulation highlights the central difficulty: the beamformer must maximize the achievable rate over the true channel while only observing noisy CSI. Classical beamformers such as MRT, ZF, and MMSE construct $\mathbf{W}$ from closed-form functions of $\widehat{\mathbf{H}}$~\cite{bjornson2017, hoydis2013}. However, these fixed mappings may not fully exploit the structured inter-user interference present in $\widehat{\mathbf{H}}$, especially under imperfect CSI and high user loading. Therefore, we reformulate the beamforming design as a data-driven function approximation problem:
\begin{equation}
    f_{\boldsymbol{\theta}}:
    (\widehat{\mathbf{H}},\rho)
    \mapsto
    \mathbf{W}_{\boldsymbol{\theta}},
\end{equation}
where $f_{\boldsymbol{\theta}}$ is a neural beamformer parameterized by $\boldsymbol{\theta}$. The learning objective is

\begin{equation}
\begin{aligned}
  \mathbf{W}_{\boldsymbol{\theta}} &= f_{\boldsymbol{\theta}}(\widehat{\mathbf{H}},\rho),\\
  \boldsymbol{\theta}^{\star}
  &= \arg\max_{\boldsymbol{\theta}}\;
  \mathbb{E}_{(\mathbf{H},\widehat{\mathbf{H}},\rho)}
  \Big[ R\big(\mathbf{H},\mathbf{W}_{\boldsymbol{\theta}}\big) \Big],
\end{aligned}
\end{equation}

subject to
\begin{equation}
\label{eq: fb_norm}
    \mathbf{W}_{\boldsymbol{\theta}}
    =
    \sqrt{P_{\mathrm{tot}}}
    \frac{\widetilde{\mathbf{W}}_{\boldsymbol{\theta}}}
    {\|\widetilde{\mathbf{W}}_{\boldsymbol{\theta}}\|_F},
\end{equation}
where $\widetilde{\mathbf{W}}_{\boldsymbol{\theta}}$ is the raw network output before power normalization. Equivalently, the model is trained by minimizing the negative sum-rate loss
\begin{equation}
    \mathcal{L}_{\mathrm{SR}}(\boldsymbol{\theta})
    =
    -
    \mathbb{E}_{(\mathbf{H},\widehat{\mathbf{H}},\rho)}
    \left[
    \sum_{k=1}^{K}
    \log_2
    \left(
    1+
    \frac{|\mathbf{h}_k^H\mathbf{w}_{\theta,k}|^2}
    {\sum_{j\neq k}|\mathbf{h}_k^H\mathbf{w}_{\theta,j}|^2+\sigma_n^2}
    \right)
    \right].
    \label{l_sr}
\end{equation}
This problem is fundamentally different from conventional supervised regression, since the optimal target beamformer is not explicitly available under imperfect CSI. Instead, the network must learn a CSI-to-precoder mapping that directly improves the physical-layer objective, namely the achievable sum-rate evaluated on the true channel. In this work, the proposed BeamTransformer parameterizes $f_{\boldsymbol{\theta}}$ by treating each user's estimated channel vector as a token, allowing self-attention to capture pairwise inter-user interference before producing a power-normalized beamforming matrix.

\begin{figure}[t]
    \centering
    \includegraphics[width=0.5\textwidth]{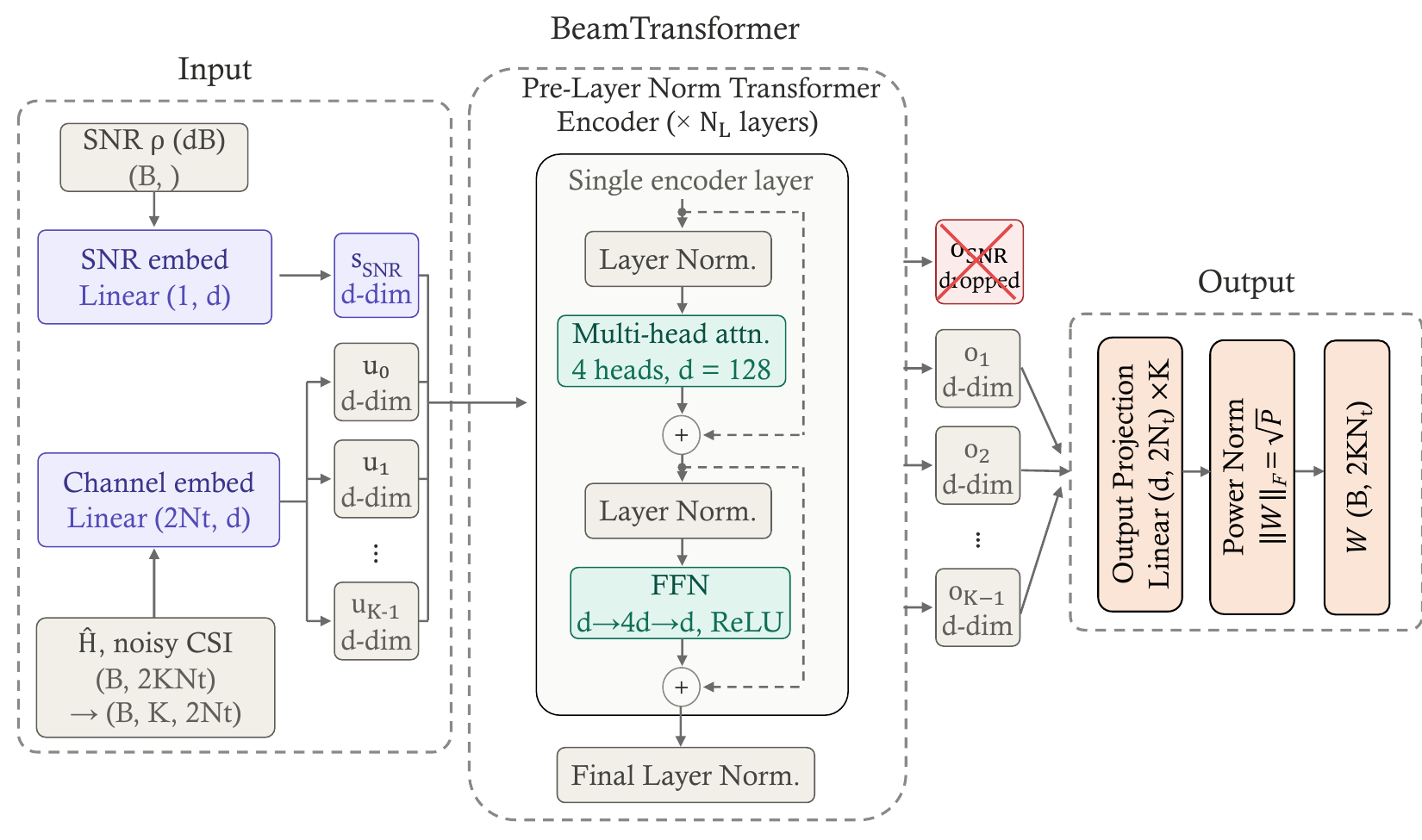}
    \caption{BeamTransformer architecture. Each user's estimated channel
    (real and imaginary parts of $\hat{\mathbf{h}}_k$, of size $2N_t$) is
    embedded as one token, and the data SNR is embedded as an extra token.
    $N_L$ pre-layer norm (LN) Transformer encoder layers (self-attention and feed-forward network (FFN), each with a
    residual connection), followed by a final LayerNorm, process the $K{+}1$
    tokens. The SNR token's output is dropped, and a shared linear layer maps
    each user's output to its beamformer, giving
    $\mathbf{W}\in\mathbb{C}^{N_t\times K}$. Here, $B$ represents batch size for training.}
    \label{fig:beamtransformer_architecture}
\end{figure}
\section{Proposed BeamTransformer Architecture}
\label{sec:beamtransformer}

In this work, we focus on multi-user downlink precoding for massive MIMO under imperfect CSI. Each user's estimated channel is treated as a token, allowing self-attention to update each user representation using information from all concurrently served users. Self-attention among channel tokens can capture multi-user interference through interactions between user representations~\cite{duan2026}. Since user ordering has no physical meaning, BeamTransformer uses shared token processing and output projections without user-specific positional encodings, yielding a permutation-equivariant mapping with respect to user ordering. Fig.~\ref{fig:beamtransformer_architecture} illustrates the overall BeamTransformer architecture.
\vspace{2mm}
\subsection{Channel-Token Representation}
Since neural networks operate on real-valued inputs, each complex channel vector is represented by concatenating its real and imaginary components,
$\mathbf{t}_k =
    \left[
    \Re(\widehat{\mathbf{h}}_k)^T,
    \Im(\widehat{\mathbf{h}}_k)^T
    \right]^T
    \in \mathbb{R}^{2N_t}$.
A shared linear embedding maps each channel token to the Transformer dimension, $\mathbf{u}_k =
    \phi_{\mathrm{ch}}(\mathbf{t}_k)
    \in \mathbb{R}^{d_{\mathrm{model}}}$ where, $k=1,\ldots,K .$
The downlink SNR is also incorporated as a conditioning token. Specifically, the normalized SNR value $\rho_{\mathrm{dB}}/30$ (to keep the value near $[-1, 1]$) is projected as
\begin{equation}
    \mathbf{u}_{\rho}
    =
    \phi_{\rho}(\rho_{\mathrm{dB}}/30)
    \in \mathbb{R}^{d_{\mathrm{model}}}.
\end{equation}
The input sequence to the Transformer is then formed as
\begin{equation}
    \mathbf{Z}^{(0)}
    =
    [
    \mathbf{u}_{\rho},
    \mathbf{u}_1,
    \ldots,
    \mathbf{u}_K
    ]
    \in
    \mathbb{R}^{(K+1)\times d_{\mathrm{model}}}.
\end{equation}
Here, the first token conditions the network on the operating SNR, while the remaining $K$ tokens represent the estimated channels of the users.

\subsection{Transformer Encoder}
The token sequence is then processed by a stack of $N_L$ Pre-Layer-Norm Transformer encoder layers, $\mathbf{Z}^{(\ell)}
    =
    \mathcal{T}_{\ell}
    \left(
    \mathbf{Z}^{(\ell-1)}
    \right)$ where, $\ell=1,\ldots,N_L$.
Each encoder layer consists of multi-head self-attention followed by a position-wise feed-forward network. The feed-forward hidden dimension is set to $4d_{\mathrm{model}}$. The self-attention operation performs token-wise mixing across all $K+1$ tokens, allowing the representation of each user to be conditioned on the estimated channels of the other users.
After the final Transformer layer, the output sequence is written as $[
    \mathbf{o}_{\rho},
    \mathbf{o}_1,
    \ldots,
    \mathbf{o}_K
    ]
    =
    \mathbf{Z}^{(N_L)} $. The SNR output token $\mathbf{o}_{\rho}$ is discarded, and the remaining user tokens are used to generate the corresponding beamforming vectors.

\subsection{Output Projection and Power Normalization}
Each user output token is projected back to a real-valued vector of dimension $2N_t$ using a shared linear projection $\widetilde{\mathbf{v}}_k = \psi(\mathbf{o}_k) \in \mathbb{R}^{2N_t}$ where $k=1,\ldots,K$. The first $N_t$ entries of $\widetilde{\mathbf{v}}_k$ represent the real part, and the remaining $N_t$ entries represent the imaginary part of the raw complex beamforming vector $\widetilde{\mathbf{w}}_k \in \mathbb{C}^{N_t}$. The raw precoding matrix is therefore $\widetilde{\mathbf{W}}_{\theta}
    =
    [
    \widetilde{\mathbf{w}}_1,
    \ldots,
    \widetilde{\mathbf{w}}_K
    ]
    \in
    \mathbb{C}^{N_t\times K}$.
To satisfy the total transmit power constraint, the final beamforming matrix is obtained by Frobenius-norm normalization, defined by Eq. (\ref{eq: fb_norm}).
Thus, BeamTransformer implements the mapping
    $f_{\theta}:
    (\widehat{\mathbf{H}},\rho_{\mathrm{dB}})
    \mapsto
    \mathbf{W}_{\theta}$,
where $\mathbf{W}_{\theta}$ always satisfies $\|\mathbf{W}_{\theta}\|_F^2=P_{\mathrm{tot}}$.

\subsection{Training Objective}
BeamTransformer is trained in two stages. First, the network is initialized by imitating the WMMSE solution~\cite{shi2011wmmse}. Let $\mathbf{W}_{\mathrm{MMSE}}$ denote the power-normalized WMMSE precoder computed from $\widehat{\mathbf{H}}$. The pre-training loss is

\begin{equation}
    \mathcal{L}_{\mathrm{pre}}(\boldsymbol{\theta})
    =
    \mathbb{E}_{(\widehat{\mathbf{H}},\rho)}
    \left[
    \left\|
    \mathbf{W}_{\boldsymbol{\theta}}(\widehat{\mathbf{H}},\rho)
    -
    \mathbf{W}_{\mathrm{WMMSE}}(\widehat{\mathbf{H}},\rho)
    \right\|_F^2
    \right],
    \label{eq:pretrain_loss}
\end{equation}
where the expectation is taken over the joint distribution of the channel estimate $\widehat{\mathbf{H}}$ and the SNR $\rho$, i.e., over the same distribution used in the learning objective. In practice, it is approximated by the empirical average over the training set. This stage provides a stable initialization near a strong classical beamforming solution.

Second, the network is fine-tuned using the achievable sum-rate objective. 
The fine-tuning loss is defined as Eq. (\ref{l_sr}).
Although the network observes only the estimated CSI $\widehat{\mathbf{H}}$ at its input, the training loss is evaluated using the true channel $\mathbf{H}$. This training strategy has also been adopted in previous studies~\cite{Lin}, and helps the model to learn CSI-robust beamformers that improve the actual received SINR under channel estimation errors.

\section{Result Analysis}

We evaluate BeamTransformer on the geometry-based channel model of Section~\ref{sec: II} with $N_t=32$ transmit antennas, $K=8$ users, $L=5$ multipath components per user, and pilot SNR $\rho_p = 15$~dB unless mentioned explicitly, against MRT, ZF, RZF, WMMSE~\cite{shi2011wmmse}, and reimplemented DL baseline LCP-Zhang et al.~\cite{zhang2022}\footnote{Official code for the baseline was not publicly available; we reimplemented it from its architectural description and matched the result closely, then trained it under the same protocol as BeamTransformer.}. The proposed model has ($d_{\text{model}}=128$, $N_L=5$ layers, $n_{\text{heads}}=4$, 1{,}008{,}448 parameters). The model is trained with AdamW (weight decay $10^{-4}$), learning rate $10^{-4}$ with ReduceLROnPlateau scheduling (factor $0.5$, patience 5, minimum $10^{-6}$) on validation sum-rate, and gradient clipping at 1.0. Training uses batch size 512, comprising 20 epochs of MSE pre-training toward the WMMSE output followed by up to 100 epochs of sum-rate fine-tuning, with early stopping (patience 25). All reported results are averaged over independent channel realizations, with 1,500 realizations per SNR point for sum-rate evaluation, 600 for CSI quality evaluation. All these realizations are generated independently of the training dataset.
\subsection{Effect of CSI Quality}
\begin{figure}[t]
    \centering
    \includegraphics[width=\linewidth]{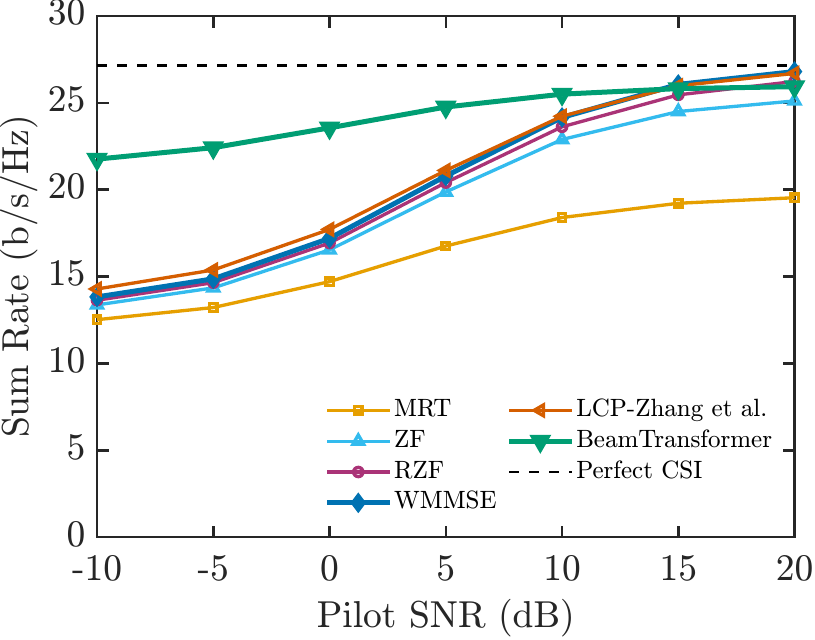}
    \caption{Achievable sum-rate versus pilot SNR (CSI quality
    ablation) for all beamformers, with $N_t=32$, $K=8$, and data
    SNR $=20$~dB. Perfect CSI corresponds to WMMSE with perfect CSI.}
    \label{fig:csi_quality}
\end{figure}

BeamTransformer's key advantage is its robustness to imperfect CSI, as shown in Fig.~\ref{fig:csi_quality}. At a pilot SNR of $-10$~dB, it achieves $21.76$~bps/Hz, compared with $13.83$~bps/Hz for WMMSE and $14.29$~bps/Hz for LCP-Zhang~\cite{zhang2022}. This advantage remains substantial in the low-CSI-quality regime but gradually narrows as the pilot SNR increases. Beyond $15$~dB, BeamTransformer becomes slightly inferior to the strongest baselines. Overall, reducing the pilot SNR from $20$ to $-10$~dB decreases the BeamTransformer rate by only $16.1\%$, compared with $48.4\%$ for WMMSE and $46.5\%$ for LCP-Zhang. This robustness may be attributed to training over varying CSI qualities, hence incorporating different levels of estimation error without explicitly providing the pilot SNR as an input.

\subsection{Sum-Rate vs. SNR}
\begin{figure}[t]
    \centering
    \includegraphics[width=\linewidth]{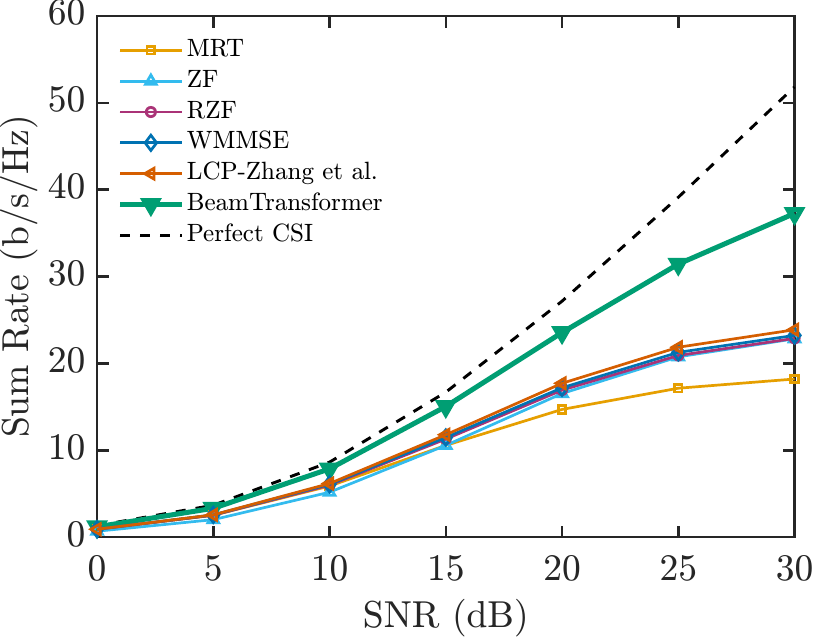}
    \caption{Achievable sum-rate vs.\ SNR for all beamformers with
    $N_t=32$, $K=8$, and pilot SNR $=0$~dB. Perfect CSI corresponds to WMMSE with perfect CSI.}
    \label{fig:sumrate_vs_snr}
\end{figure}

Fig.~\ref{fig:sumrate_vs_snr} evaluates the sum-rate versus data SNR under imperfect CSI, with the pilot SNR fixed at $0$~dB. BeamTransformer consistently outperforms all baselines, and its advantage becomes more pronounced as the data SNR increases. At $20$~dB, it achieves $23.56$~bps/Hz, compared with $17.2$~bps/Hz for WMMSE and $17.72$~bps/Hz for LCP-Zhang, while at $30$~dB it reaches $37.27$~bps/Hz versus only about $23$~bps/Hz for the other two strong baselines. This widening gap indicates that BeamTransformer better exploits increased transmit SNR under poor CSI, whereas the competing methods become increasingly limited by channel-estimation errors. As shown in Fig.~\ref{fig:csi_quality}, the advantage gradually narrows with increasing pilot SNR, although BeamTransformer remains competitive when higher-quality CSI is available.

\subsection{Generalization to the Number of Users}

\begin{table}[!t]
\centering
\caption{Sum-rate (bps/Hz) versus user loading at SNR $= 20$\,dB and $\rho_p = 0$\,dB ($N_t = 32$). BT and LCP-Zhang are trained at $K = 8$ only and tested without retraining.}
\label{tab:user_loading}
\setlength{\tabcolsep}{5pt}
\footnotesize
\begin{tabular}{ccccccc}
\hline
$K$ & MRT & ZF & RZF & WMMSE & LCP-Zhang & \textbf{BT} \\
\hline
4  & 11.46 & 12.96 & 13.00 & 13.08 & 11.98$^{\dagger}$ & \textbf{16.19} \\
8  & 14.71 & 16.54 & 16.93 & 17.20 & 17.72 & \textbf{23.56} \\
16 & 17.63 & 15.72 & 18.93 & 19.97 & $\times$ & \textbf{29.61} \\
32 & 19.72 & 1.32  & 19.48 & 23.32 & $\times$ & \textbf{32.07} \\
\hline
\end{tabular}
\vspace{2pt}
\parbox{\columnwidth}{\scriptsize BT: BeamTransformer; LCP-Zhang: the network of Zhang \textit{et al.} $^{\dagger}$Absent users are zero-filled and the outputs are rescaled to full transmit power. $\times$: not applicable, since the output layer size is fixed by the training $K$, so the network cannot serve more than 8 users.}
\end{table}

Table~\ref{tab:user_loading} reports the sum rate for $K\in\{4,8,16,32\}$ at SNR $=20$\,dB and $\rho_p=0$\,dB. BeamTransformer and LCP-Zhang are trained only at $K=8$ and evaluated without retraining. Due to its shared token-wise architecture and absence of positional encoding, BeamTransformer supports arbitrary $K$, whereas LCP-Zhang can only handle fewer users through zero-filling~\cite{zhang2022}. Classical precoders naturally accommodate varying $K$ by recomputing the precoders for each channel realization.
BeamTransformer achieves the highest sum rate at all tested loads, outperforming WMMSE by $24\%$, $37\%$, $48\%$, and $38\%$ for $K=4$, $8$, $16$, and $32$, respectively. From $K=8$ to $K=32$, BeamTransformer gains $8.51$\,bps/Hz, compared with $6.12$\,bps/Hz for WMMSE and $2.55$\,bps/Hz for RZF, while ZF degrades to $1.32$\,bps/Hz at $K=32$. LCP-Zhang also degrades at $K=4$, consistent with its training without zero-filled inputs. These results demonstrate that BeamTransformer can generalize across a wide range of user loads without retraining, including beyond its training point.
\subsection{Impact of Channel Tokenization and Self-Attention}
\label{subsec:arch_ablation}
\begin{table}[!t]
\centering
\caption{Ablation study at SNR $=20$\,dB and $\rho_p=0$\,dB ($N_t=32$, $K=8$). Gains are relative to Flat-MLP without the SNR input.}
\label{tab:arch_ablation}
\setlength{\tabcolsep}{6pt}
\footnotesize
\begin{tabular}{lccc}
\hline
Model & Params & Sum-rate (bps/Hz) & Gain \\
\hline
Flat-MLP w/o SNR & 1.02\,M & 10.93 & -- \\
Flat-MLP with SNR & 1.02\,M & 10.89 & $-$0.4\% \\
BT w/o SNR token & 1.01\,M & 23.22 & +112\% \\
\textbf{BT with SNR token} & 1.01\,M & \textbf{23.56} & \textbf{+116\%} \\
\hline
LCP-Zhang & 0.008\,M & 17.72 & +62\% \\
WMMSE & -- & 17.20 & +57\% \\
\hline
\end{tabular}
\end{table}
Table~\ref{tab:arch_ablation} compares BeamTransformer with a Flat-MLP of similar size (about $1$\,M parameters), trained on the same data and with the same procedure. The Flat-MLP processes $\hat{\mathbf{H}}$ as a single flattened vector, whereas BeamTransformer represents each user channel as a token and captures inter-user dependencies through self-attention.
Without SNR information, channel tokenization and self-attention increase the sum rate from $10.93$ to $23.22$~bps/Hz, a $112\%$ gain. Since the models are matched in size and training, this improvement is attributed to the architecture. The token-based design naturally captures user symmetry through shared weights, while self-attention enables each beam to account for the channels of other users and hence inter-user interference.
Adding the SNR token further increases the sum rate to $23.56$~bps/Hz, the best result in Table~\ref{tab:arch_ablation}, while providing little benefit to the Flat-MLP. Overall, BeamTransformer more than doubles the sum rate of the Flat-MLP and outperforms LCP-Zhang and WMMSE by $33\%$ and $37\%$ at SNR=20dB and $\rho_p$=0dB, respectively, demonstrating the benefit of the proposed architecture under poor CSI.
\section{Conclusion}
This letter introduced BeamTransformer, a Transformer precoder for multiuser massive-MIMO downlink with imperfect CSI that combines shared per-user channel tokens with cross-user self-attention. For $N_t=32$, $K=8$, SNR $=20$\,dB, and pilot SNR $\rho_p=0$\,dB, BT achieves $23.56$\,bps/Hz, outperforming WMMSE by $37\%$ and LCP-Zhang by $33\%$. Its CPU inference time is $2.28$\,ms per channel, versus $1.61$\,ms for LCP-Zhang and $36.95$\,ms for WMMSE. Although slower than LCP-Zhang and the linear precoders, BeamTransformer provides a substantial sum-rate advantage at low pilot SNR, while WMMSE performs slightly better beyond $\rho_p=15$\,dB. Ablation results show that tokenization and self-attention together more than double the sum-rate of a similarly sized MLP with flattened channel estimation features. Moreover, trained only at $K=8$, the proposed method generalizes to $K=4$, $16$, and $32$ without retraining. Nevertheless, the present evaluation is limited to a single-cell geometry-based ULA channel model with ($N_t=32$), and the current architecture does not directly support different BS antenna count. The performance advantage also narrows as CSI quality improves, while the model incurs higher inference latency than lightweight alternatives. Future work will evaluate standardized channel models, investigate antenna-count-agnostic architectures, and explore more hardware-efficient implementations for low-latency deployment.

\bibliographystyle{IEEEtran}



\end{document}